\documentclass[conference,a4paper,10pt]{IEEEtran}
\IEEEoverridecommandlockouts

\usepackage[a4paper,top=19mm,bottom=43mm,left=13mm,right=13mm,columnsep=6.3mm]{geometry}
\usepackage{cite}
\usepackage{amsmath,amssymb}
\usepackage{graphicx}
\usepackage{booktabs}
\usepackage{multirow}
\usepackage{xcolor}
\graphicspath{{figures/}}
\makeatletter
\renewcommand{\@IEEEfigurecaptionsepspace}{\vskip 3pt\relax}
\makeatother
\begin{document}

\title{ASIQ: Adaptive-Scale Integer Quantization and FeFET--RRAM Computing-in-Memory Co-Design for Accurate Low-Bit Transformer Inference%
\thanks{This work was supported by National Key R\&D Program of China (2022YFB4400300), NSFC (92564302, 62534002, 62274003) and 111 Project (B18001), in part by the STIC under Grant QYJS-2022-1501-B and the National Micro/Nano Fabrication Laboratory of Peking University.}}
\author{\IEEEauthorblockN{Wenshuai Yao\textsuperscript{1\textdagger}, Wenyong Zhou\textsuperscript{2\textdagger}, Zhiyuan Ning\textsuperscript{1}, Runteng Zhu\textsuperscript{1}, Yizhe Chen\textsuperscript{3}, Yuannuo Feng\textsuperscript{3},\\
Yuang Ma\textsuperscript{4}, Hanyong Shao\textsuperscript{1}, Ru Huang\textsuperscript{1,5}, and Kechao Tang\textsuperscript{1,5*}%
\thanks{\textsuperscript{\textdagger}Contributed equally.}%
\thanks{\textsuperscript{*}Corresponding author.}}
\IEEEauthorblockA{\textsuperscript{1}\,School of Integrated Circuits, Peking University, Beijing, China\\
\textsuperscript{2}\,Department of Electrical and Computer Engineering, The University of Hong Kong, Hong Kong, China\\
\textsuperscript{3}\,School of Integrated Circuit Science and Engineering, Beihang University, Beijing, China\\
\textsuperscript{4}\,School of Microelectronics, University of Science and Technology of China, Hefei, China\\
\textsuperscript{5}\,Beijing Advanced Innovation Center for Integrated Circuits, Beijing, China}}
\IEEEaftertitletext{\vspace{-\baselineskip}}
\maketitle
\thispagestyle{empty}

\begin{abstract}
Analog computing-in-memory (CIM) offers a promising route to energy-efficient Transformer inference through massively parallel in situ computation.
However, under array-wise low-bit uniform quantization, sparse weight outliers can limit the resolution available to densely clustered small-magnitude weights.
Increasing integer precision typically requires finer RRAM conductance control or additional bit-sliced cells, imposing stricter device requirements or greater hardware overhead.
Although fine-grained group-wise quantization improves local resolution, it can fragment analog accumulation and incur scale-dependent peripheral overhead, compromising the efficiency benefits of CIM.
We propose Adaptive-Scale Integer Quantization (ASIQ), a CIM-friendly quantization scheme that combines low-bit integer mantissas with discrete adaptive scales.
We introduce a 1FeFET--1RRAM cell that stores scale levels in FeFET threshold-voltage states and mantissas in RRAM conductance states, limiting the RRAM precision requirement to low-bit mantissa storage.
Threshold-selective cumulative readout and local shift accumulation support per-weight scales within a shared array.
We evaluate ASIQ across 28 models spanning vision, language, and multimodal tasks.
Under a 5-bit weight budget, ASIQ reduces \(L_2\) quantization error by 24.5\% on ViT-Base and 28.4\% on Qwen2.5-7B relative to INT5, and lowers Qwen3-8B C4 perplexity from 16.09 to 13.38.
Evaluations incorporating CIM simulators and measured FeFET characteristics show improved tolerance to RRAM conductance variation and limited on/off ratios.
\end{abstract}

\suppressfloats[t]
\begin{figure}[t]
    \centering
    \includegraphics[width=\columnwidth]{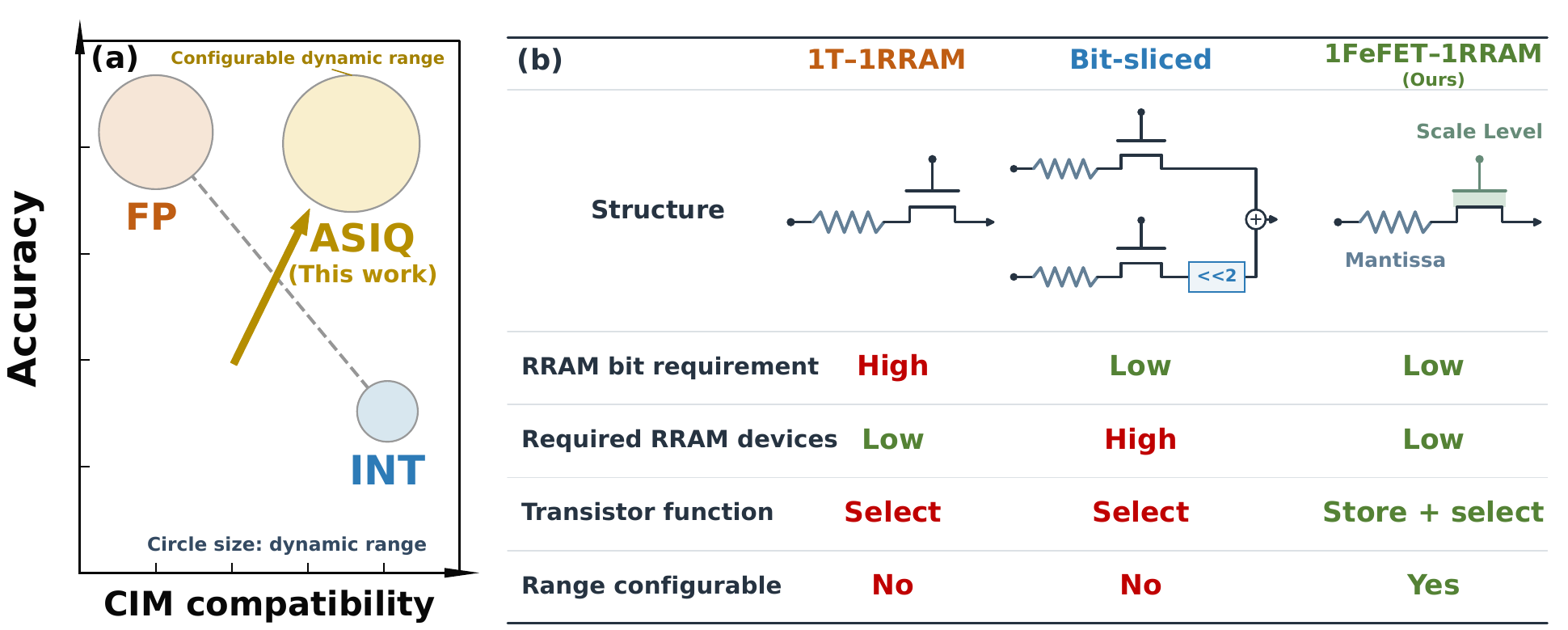}
    \caption{ASIQ overview. (a) Quantization format comparison. (b) CIM cell design comparison.}
    \label{fig:teaser}
\end{figure}

\section{Introduction}
Transformer models are widely used in vision, language, and multimodal applications~\cite{vit,qwen25,qwen25vl}, but their growing parameter counts make inference increasingly constrained by memory movement and matrix multiplication cost~\cite{squeezellm,smoothquant}.
Analog computing-in-memory (CIM) performs matrix--vector multiplication (MVM) directly in memory arrays, reducing weight-transfer overhead and enabling highly parallel computation~\cite{ielmini2018}.

However, accurately representing model weights with low-precision memory devices remains challenging.
In large language models (LLMs), weight distributions commonly exhibit a high density of small-magnitude values and sparse large-magnitude outliers~\cite{squeezellm}.
For low-bit uniform integer (INT) quantization with a single scale, a wider range reduces small-weight resolution, whereas a narrower range increases outlier clipping.
Increasing integer precision can alleviate this problem, but storing more bits per RRAM cell within a fixed conductance window reduces state spacing and requires more precise programming~\cite{rramreview2020}.
Bit slicing distributes weight bits across multiple low-bit cells, which can increase array and peripheral circuit overhead~\cite{xiao2022,raella}.

Fine-grained group-wise quantization addresses this issue by assigning smaller groups their own scales, thereby adapting to local weight ranges~\cite{qbert,zeroquant}.
In large-array analog CIM, this can require segmented accumulation or additional scale processing, reducing parallelism or increasing peripheral overhead~\cite{nagel2021,raella}.
Low-bit floating-point (FP) formats offer another route by using nonuniform quantization levels to accommodate diverse weight magnitudes~\cite{llmfp4}.
Mapping such formats to analog CIM can require nonuniform conductance encoding or additional exponent processing, increasing representation or peripheral complexity.
As illustrated in Fig.~\ref{fig:teaser}(a), the challenge is to combine flexible dynamic-range adaptation with efficient analog accumulation using low-precision memory devices.

In this work, we propose Adaptive-Scale Integer Quantization (ASIQ), a CIM-oriented weight representation that combines low-bit integer mantissas with discrete adaptive scales.
ASIQ assigns each weight a scale from a shift-compatible set while retaining a shared base scale for each array-wise quantization block.
To efficiently realize ASIQ in hardware, we further co-design a 1FeFET--1RRAM cell, as shown in Fig.~\ref{fig:teaser}(b), which stores scale levels in FeFET threshold-voltage states and mantissas in RRAM conductance states.
Unlike the selection-only transistor in conventional 1T--1RRAM cells, the FeFET combines nonvolatile scale storage with scale-selective gating for multi-step readout.

The contributions of this work are summarized as follows:
\begin{itemize}
    \item We propose ASIQ, a CIM-oriented quantization scheme and data format that combines low-bit integer mantissas with per-weight discrete scale levels under a shared per-array base scale.

    \item We co-design a 1FeFET--1RRAM cell that stores scale levels in the FeFET and mantissas in the RRAM.
    The corresponding array architecture supports ASIQ through threshold-selective multi-step readout and shift-and-accumulate operations.

    \item We evaluate ASIQ across 28 models and 64 model--task combinations.
    With configurations fixed across models and tasks, ASIQ outperforms INT4 in all 64 combinations and INT5 in 61 of 64.
    Device measurements support threshold-selective readout, while CIM simulations characterize robustness to RRAM nonidealities and hardware trade-offs.
\end{itemize}

\section{Background and Related Work}

\subsection{Analog Computing-in-Memory}
\label{sec:cim}
Analog CIM performs MVM directly within memory arrays by encoding weights as cell conductances and accumulating products in the current domain~\cite{ielmini2018}.
As illustrated in Fig.~\ref{fig:application-background}(a), input voltages $V_i$ drive the array rows, and the current collected on column $j$ obeys
\begin{equation}
    I_j = \sum_{i} G_{ij} V_i,
    \label{eq:cim_mvm}
\end{equation}
where $G_{ij}$ is the conductance encoding weight $w_{ij}$.

Large analog CIM arrays amortize DAC, ADC, and peripheral overheads across parallel multiply--accumulate operations.
Conversely, partitioning an MVM into smaller segments incurs additional conversions and partial-sum accumulation~\cite{raella}.

Uniform integer quantization is thus the native data format of analog CIM: with a scale $\Delta$ shared by all weights in an array, $w_{ij} = \Delta k_{ij}$ with integer $k_{ij}$, column currents directly form integer dot products, and a single digital rescaling per output suffices.
If independently scaled groups split a column's dot product, their partial sums require separate rescaling before accumulation.
The number of resolvable conductance states limits the integer precision per cell~\cite{rramreview2020}.

\subsection{Weight Distributions and Quantization}
\label{sec:quantization}
\begin{figure}[!t]
    \centering
    \includegraphics[width=\columnwidth]{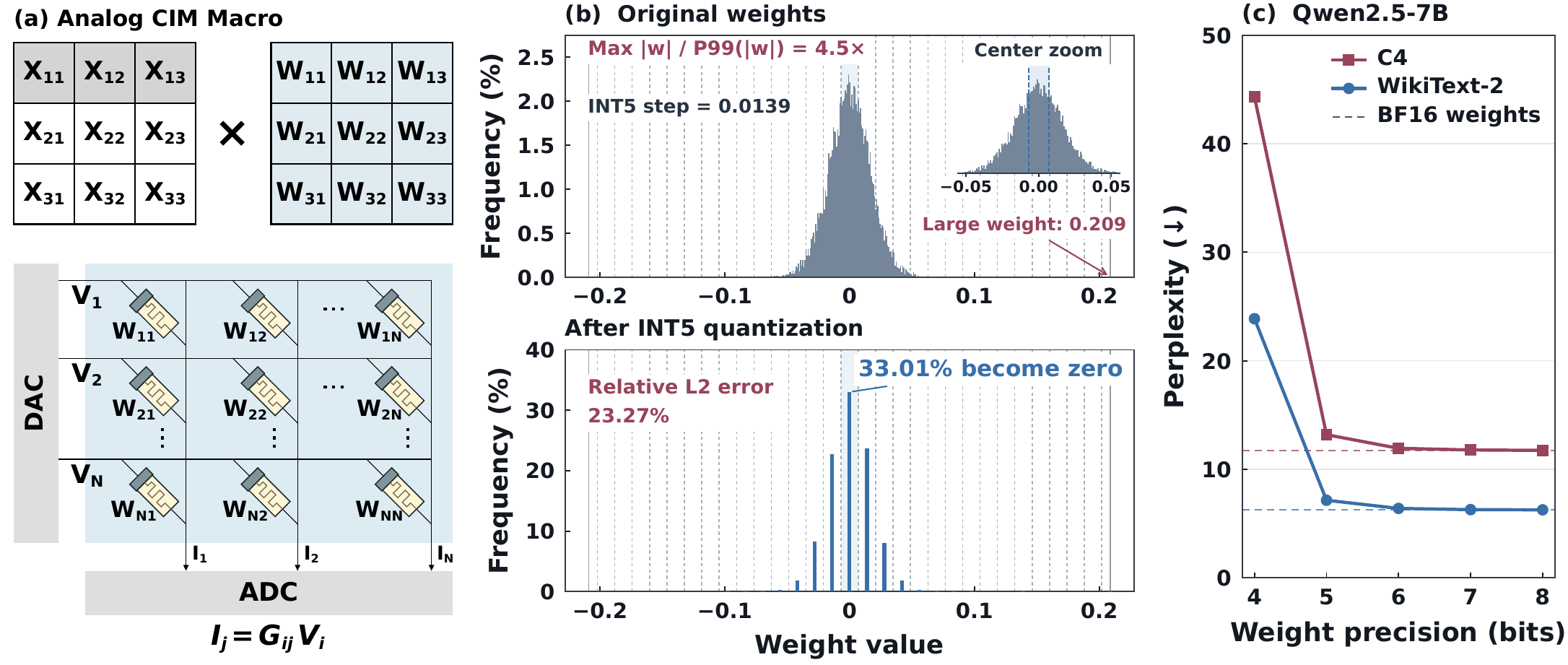}
    \caption{(a) Analog CIM macro. (b) Weight distribution and (c) perplexity of Qwen2.5-7B under low-bit weight quantization.}
    \label{fig:application-background}
\end{figure}

LLM weights cluster near zero, with sparse large-magnitude outliers (Fig.~\ref{fig:application-background}(b)).
For symmetric integer quantization, a weight $w$ is approximated as~\cite{nagel2021}
\begin{equation}
    \hat{w} = \alpha \cdot q, \qquad q = \mathrm{clip}\left(\mathrm{round}\left(\frac{w}{\alpha}\right), -Q, Q\right),
    \label{eq:int_quant}
\end{equation}
where $\alpha$ is a shared scale and $Q = 2^{b-1}-1$ for a $b$-bit signed integer.
When one scale covers a large weight block, outliers enlarge the range and reduce resolution near zero.
Increasing the bit width can improve accuracy, as reflected in Fig.~\ref{fig:application-background}(c), but demands more RRAM conductance levels, higher-resolution data conversion, or additional bit slices.

Prior work addresses this outlier problem along four routes.
Group-wise quantization assigns per-group scales to recover local resolution~\cite{qbert,zeroquant}, but can fragment column-wise accumulation~\cite{nagel2021}.
Nonuniform or floating-point quantization accommodates diverse magnitudes~\cite{llmfp4,squeezellm,chen2027nanq} but may require nonuniform conductance states or additional digital exponent alignment in the periphery.
Outlier-isolation methods retain selected weights in a separate high-precision sparse component~\cite{squeezellm}, requiring an additional sparse computation path.
Algorithm-level transformations can mitigate outlier effects~\cite{awq,quip,spinquant} and are orthogonal to the proposed weight representation.
The design challenge is to combine fine-grained range adaptation with parallel analog accumulation within a shared array.

\begin{figure}[!t]
    \centering
    \includegraphics[width=\columnwidth]{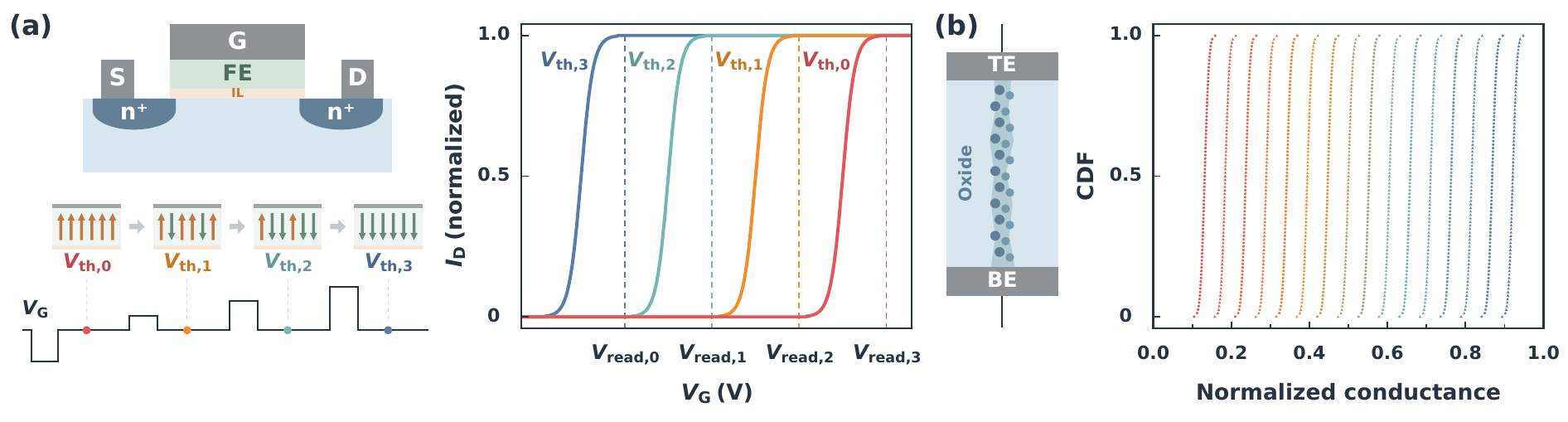}
    \caption{Device characteristics. (a) FeFET threshold-voltage states and selective conduction. (b) RRAM multilevel conductance states.}
    \label{fig:device-background}
\end{figure}

\subsection{FeFET and RRAM Devices}
\label{sec:devices}
Ferroelectric field-effect transistors (FeFETs) provide nonvolatile threshold-voltage states programmed through ferroelectric polarization switching~\cite{jerry2017}.
In Fig.~\ref{fig:device-background}(a), polarization shifts the transfer characteristics, and increasing the read gate voltage enables conduction from lower- to higher-threshold states.
All cells sharing a threshold state respond to the same read voltage, making the threshold state a natural group address.

Resistive random-access memory (RRAM) stores information in nonvolatile conductance states controlled by electrical programming~\cite{rramreview2020}.
As illustrated in Fig.~\ref{fig:device-background}(b), multiple conductance levels enable multibit storage in a single cell.
Within a fixed conductance window, more levels reduce their spacing, requiring finer programming and reducing tolerance to conductance variations~\cite{rramreview2020}.

Hybrid FeFET--RRAM structures~\cite{lu2025} have previously been explored and fabricated for logic operations~\cite{ding2024}, but remain largely unexplored as weight-storage cells for analog CIM.

\section{Methodology}
\label{sec:methodology}
ASIQ co-designs the quantization format, the hybrid memory-cell encoding, and the CIM execution flow.
As shown in Fig.~\ref{fig:asiq-quantization}, each weight is represented by a low-bit mantissa and a discrete scale.
The mantissa and the scale are stored in the RRAM conductance and FeFET threshold-voltage states, respectively, and their contributions are computed and accumulated in parallel through a threshold-selective multi-step readout in the same CIM array.

\subsection{Adaptive-Scale Integer Quantization}
\label{sec:asiq}
\begin{figure}[t]
    \centering
    \includegraphics[width=\columnwidth]{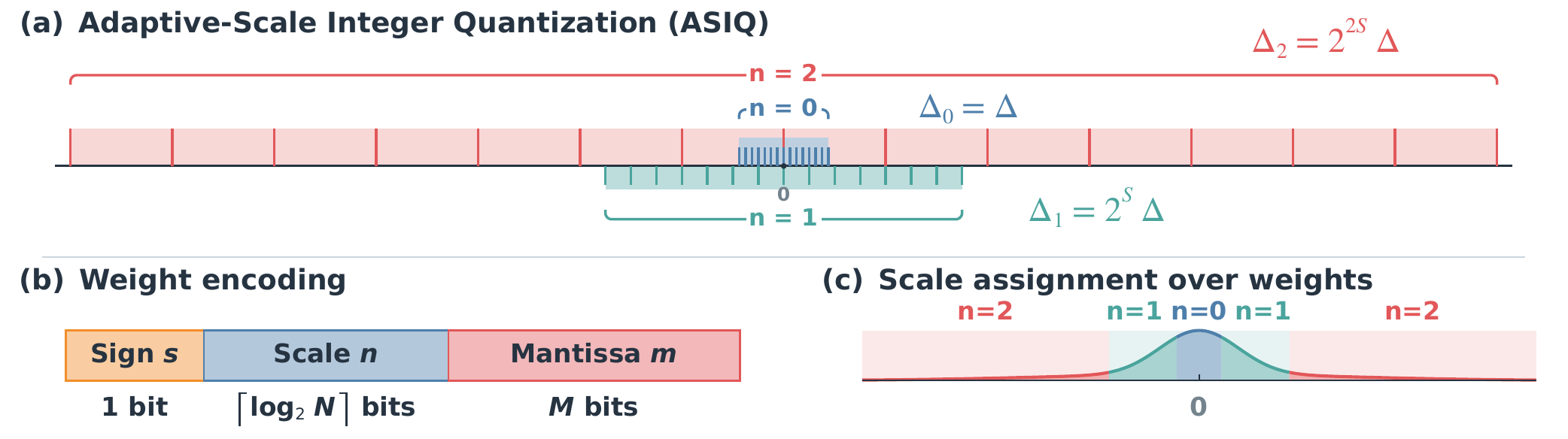}
    \caption{ASIQ format. (a) Quantization intervals. (b) Weight encoding. (c) Scale assignment.}
    \label{fig:asiq-quantization}
\end{figure}

ASIQ represents each weight by a low-bit mantissa and a discrete scale.
As illustrated in Fig.~\ref{fig:asiq-quantization}(a), the representation uses $N$ scales separated by a fixed step of $S$ bits:
\begin{equation}
    \Delta_n = 2^{nS}\,\Delta, \qquad n \in \{0, 1, \ldots, N-1\},
    \label{eq:asiq_ladder}
\end{equation}
where $\Delta$ is the base step shared by all weights in the array.
Each weight is represented as $\hat{w} = s\,m\,\Delta_n$, where $s \in \{\pm 1\}$ encodes the sign and $m \in \{0, 1, \ldots, 2^M-1\}$ is an $M$-bit unsigned mantissa.
Its binary encoding uses $B = 1 + M + \lceil \log_2 N \rceil$ bits (Fig.~\ref{fig:asiq-quantization}(b)).

The base step is normalized so that the coarsest scale covers the largest weight magnitude in the array:
\begin{equation}
    \Delta = \frac{\max_w |w|}{(2^M-1)2^{S(N-1)}}.
    \label{eq:asiq_base_step}
\end{equation}
For each full-precision weight $w$, a candidate mantissa is computed at every scale:
\begin{equation}
    m_n(w) = \mathrm{clip}\left(\mathrm{round}\left(\frac{|w|}{\Delta_n}\right), 0, 2^M-1\right).
    \label{eq:mantissa_assignment}
\end{equation}
ASIQ then selects the scale and mantissa that minimize the reconstruction error:
\begin{equation}
    n^* = \arg\min_{0\le n<N}\bigl|\,|w|-\Delta_n m_n(w)\,\bigr|, \qquad m^* = m_{n^*}(w).
    \label{eq:scale_assignment}
\end{equation}
Ties are resolved by choosing the smallest scale index.
In Fig.~\ref{fig:asiq-quantization}(c), fine scales give narrow intervals for small-magnitude weights, while coarse scales cover larger weights.

Adjacent scales differ by a factor of $2^S$, so $S$-bit shifts align their contributions for accumulation without dedicated multipliers.
All ranges are anchored at zero, eliminating zero-point storage and handling.

\suppressfloats[t]

\subsection{1FeFET--1RRAM Cell for ASIQ Encoding}
\label{sec:hybrid_cell}
\begin{figure*}[!t]
    \centering
    \includegraphics[width=\textwidth]{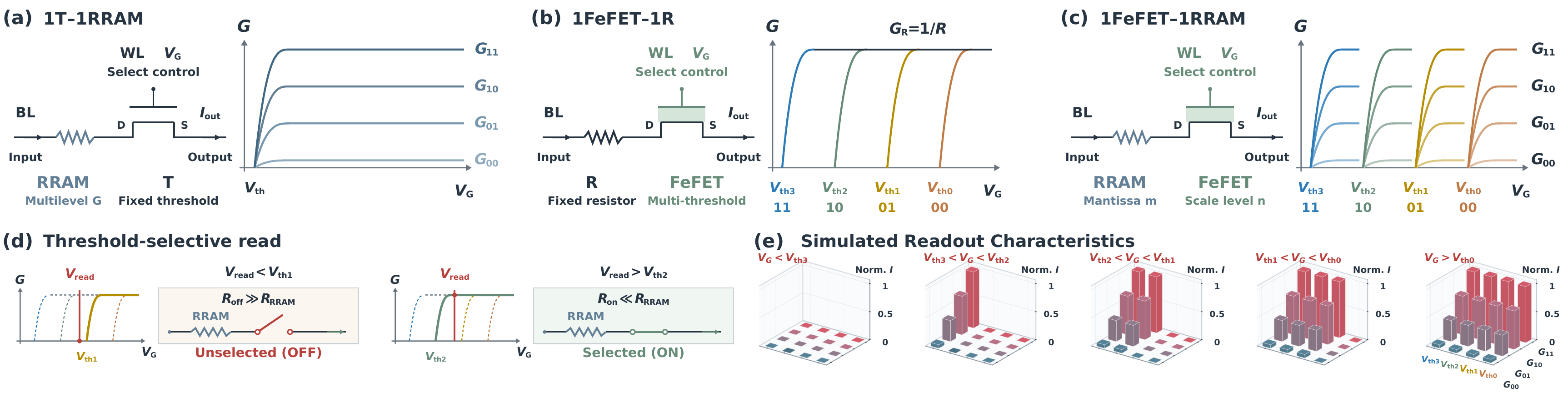}
    \caption{(a)--(c) Structures and transfer characteristics of 1T--1RRAM, 1FeFET--1R, and the proposed 1FeFET--1RRAM cell. (d) Threshold-selective readout. (e) Simulated readout characteristics.}
    \label{fig:hybrid-cell}
\end{figure*}

Fig.~\ref{fig:hybrid-cell} compares the structures and transfer characteristics of the proposed cell with two conventional counterparts.
In the 1T--1RRAM cell (Fig.~\ref{fig:hybrid-cell}(a)), a selection transistor connects an RRAM device to the read path, and the cell conductance follows the programmed RRAM conductance state.
In the 1FeFET--1R cell (Fig.~\ref{fig:hybrid-cell}(b)), a fixed resistor limits current. Programming the FeFET threshold shifts the transfer characteristic along the gate-voltage axis, and the cell conducts only when the read gate voltage exceeds the stored threshold.
In the proposed 1FeFET--1RRAM cell, a programmable-threshold FeFET replaces the selection transistor.
Under the resistance-separation condition described below, the FeFET sets the turn-on point and the RRAM predominantly determines the ON-state conductance (Fig.~\ref{fig:hybrid-cell}(c)).

\begin{figure*}[!t]
    \centering
    \includegraphics[width=\textwidth]{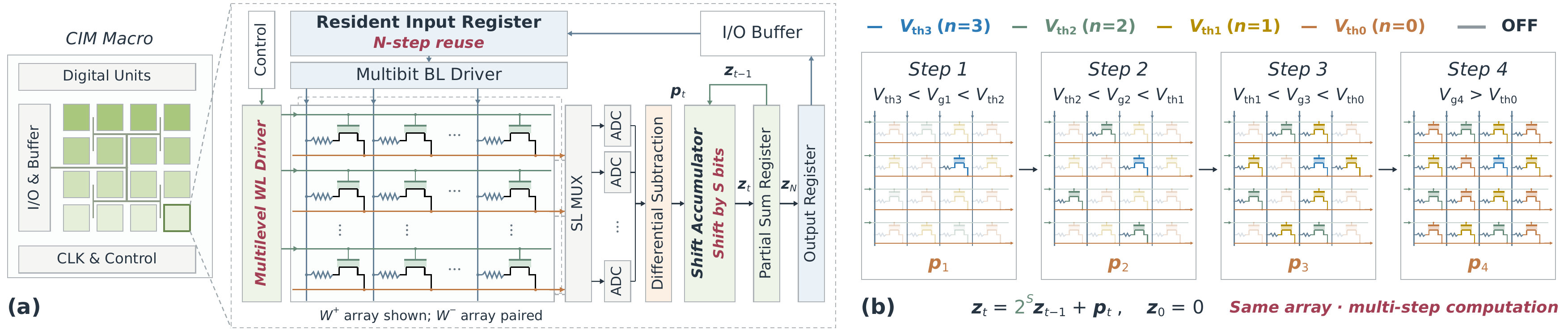}
    \caption{(a) ASIQ CIM macro with input reuse and local shift accumulation. (b) Threshold-selective cumulative multi-step readout.}
    \label{fig:array-compute}
\end{figure*}

The proposed cell maps scale index $n$ to the FeFET threshold-voltage state $V_{\mathrm{th},n}$ and mantissa $m$ to the RRAM conductance $G_m$.
Ideally, $G_m = G_{\min} + m\,\Delta G$, with minimum conductance $G_{\min}$ and uniform step $\Delta G$.

During readout, the FeFET acts as a switch.
It connects the RRAM to the read path when the applied gate voltage exceeds the programmed threshold, $V_{\mathrm{read}} > V_{\mathrm{th},n}$ (Fig.~\ref{fig:hybrid-cell}(d)).
For this switch to be transparent to the stored mantissa, its ON- and OFF-state resistances must bracket the RRAM resistance, $R_{\mathrm{FeFET,on}} \ll R_{\mathrm{RRAM}} \ll R_{\mathrm{FeFET,off}}$: the selected-cell current is then approximately proportional to $G_m$, whereas an unselected cell contributes essentially no current.
Moreover, the gating condition is cumulative: each read voltage activates every cell whose threshold voltage lies below it.
As shown in Fig.~\ref{fig:hybrid-cell}(e), sweeping the gate read voltage therefore activates the threshold states in sequence while preserving their mantissa-dependent current levels.
This property enables scale information and mantissa information to be accessed separately within one cell.

\subsection{ASIQ CIM Macro and Cumulative Multi-Step Computation}
\label{sec:asiq_macro}
Fig.~\ref{fig:array-compute}(a) shows the proposed ASIQ CIM macro.
The 1FeFET--1RRAM array stores ASIQ weights, while a resident input register and multibit bitline drivers apply the same input vector during multiple read steps, and a multilevel wordline driver generates the gate read voltage for each step.
Differential array pairs support signed weights~\cite{yao2026cafe}.
Paired cells share the same programmed FeFET threshold state, with their nominal conductance difference encoding the signed mantissa.
The ADC, shift accumulator, and partial-sum register reconstruct the final MVM output.

As illustrated in Fig.~\ref{fig:array-compute}(b), scale indices are mapped to FeFET threshold states in reverse order, so that the coarsest scale turns on first.
Increasing the read voltage activates the next finer scale group while previously selected cells remain conducting.
For an input vector $\mathbf{x}$, step $t$ produces the signed mantissa partial sum
\begin{equation}
    p_t = \sum_{i \in \mathcal{A}_t} x_i s_i m_i,
    \label{eq:partial_sum}
\end{equation}
where $\mathcal{A}_t$ contains all cells conducting at step $t$.
The local shift accumulator updates its state through a fixed $S$-bit shift and addition:
\begin{equation}
    z_t = 2^S z_{t-1} + p_t, \qquad z_0 = 0.
    \label{eq:horner}
\end{equation}

A weight with scale index $n$ contributes in the last $n+1$ read steps, yielding the effective scale factor
\begin{equation}
    a_n = \sum_{r=0}^{n} 2^{rS}.
    \label{eq:effective_multiplier}
\end{equation}
Cumulative scaling preserves the finest scale ($a_0=1$) and extends the integer range beyond the power-of-two ladder.
At the same weight range and mantissa width, normalization yields a smaller base step and finer resolution near zero.

For this cumulative implementation, $a_n$ replaces $2^{nS}$ in the weight representation, base-step normalization, and scale selection of Section~\ref{sec:asiq}.
Weights are therefore quantized as $\hat{w}=s\,m\,a_n\Delta$ before programming, with $\Delta=\max_w |w|/[(2^M-1)a_{N-1}]$.
After $N$ read steps, the reconstructed output is $y = \Delta z_N = \sum_i x_i \hat{w}_i$.
Quantization thus uses the same scale ladder realized by the readout sequence.

This procedure supports per-weight scales within the same differential array pair, with readout overhead governed by $N$.
Direct accumulation avoids differencing consecutive readouts to isolate individual scale groups, removing the need for an additional subtractor and previous-readout register.
Scale reconstruction requires only fixed shifts and additions without dedicated scale multipliers, while the arrays and converters are reused across steps.
Keeping inputs resident and partial sums local avoids repeated input loading and intermediate-result transfers.

\section{Evaluation}
\label{sec:evaluation}
\subsection{Experimental Setup}
We evaluate ASIQ against INT quantization across 64 model--task combinations on 28 pretrained models: 10 vision, 16 language, and two vision--language models.
Benchmarks cover ImageNet~\cite{imagenet} and its distribution shifts~\cite{imagenetv2,imagenetr} for image classification, WikiText-2 and C4~\cite{wikitext,c4} for language modeling, commonsense reasoning~\cite{hellaswag,piqa,arc,winogrande}, and visual question answering~\cite{ai2d,textvqa,chartqa,docvqa}.
Unless otherwise stated, each $128\times128$ array shares a base scale, and quantized linear layers use per-token INT8 activations.
ASIQ uses the cumulative scales in~\eqref{eq:effective_multiplier}. End-to-end tests fix each $(M,S,N)$ across models and tasks.
We measure global relative $L_2$ error for weight reconstruction.

Our robustness and hardware evaluations combine measured FeFET characteristics~\cite{zhu2025beol} with an adapted simulation framework based on NeuroSim~\cite{neurosim} and CiMLoop~\cite{cimloop}. We estimate area, latency, and dynamic energy at 45\,nm and 200\,MHz.

\subsection{Results and Analysis}
\begin{figure}[!t]
    \centering
    \includegraphics[width=\columnwidth]{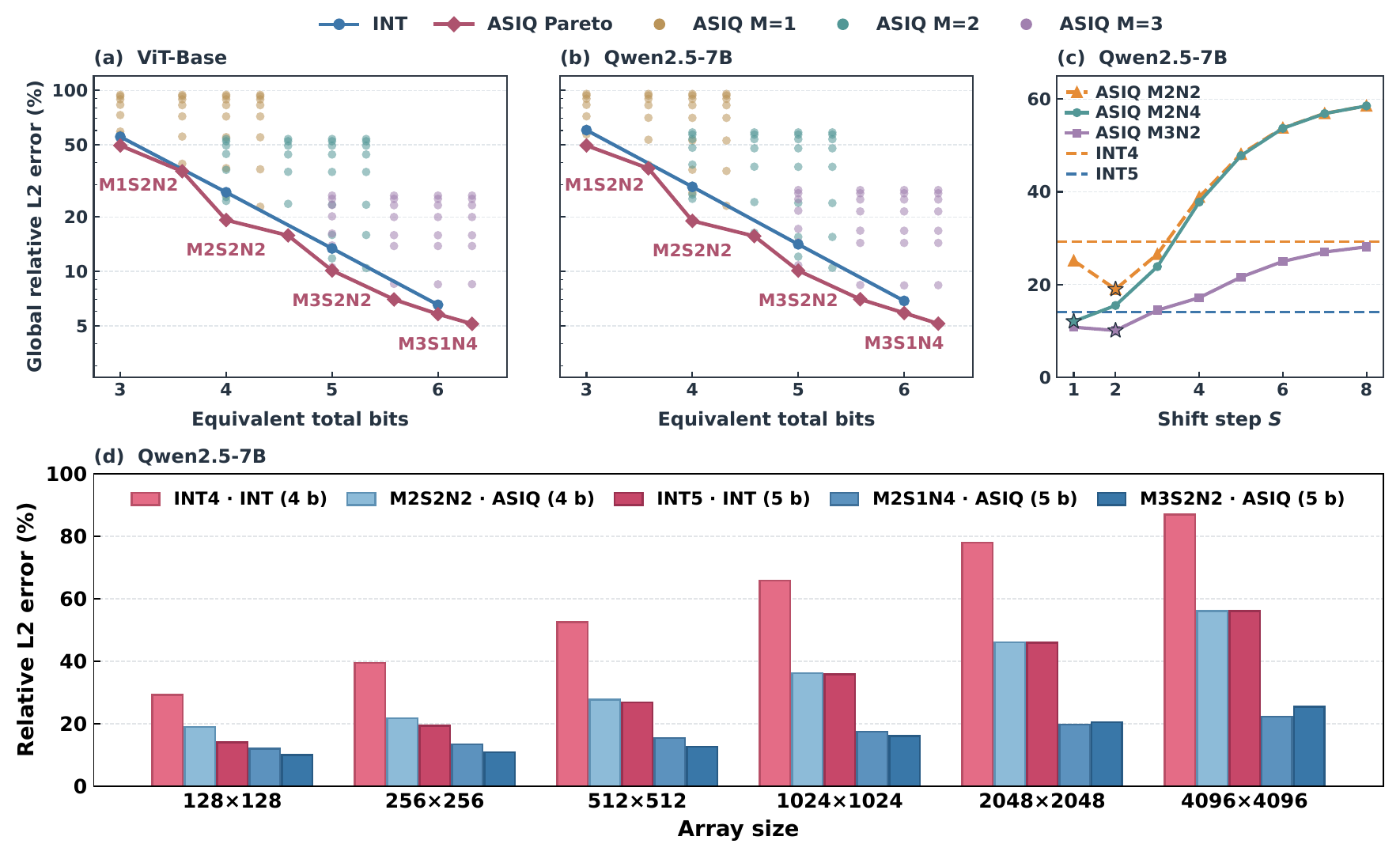}
    \caption{Weight quantization error versus state-equivalent bit capacity in (a) and (b), shift step $S$ in (c), and array size in (d).}
    \label{fig:quantization-analysis}
\end{figure}

\textbf{Quantization accuracy and mechanism.}
Fig.~\ref{fig:quantization-analysis}(a) and (b) compare weight reconstruction using state-equivalent bit capacity.
For ASIQ, $B_{\mathrm{eq}}=1+M+\log_2 N$ accounts for the sign, $2^M$ RRAM conductance states, and $N$ FeFET threshold states.
Compared with INT5, M3S2N2 reduces relative $L_2$ error at 5 bits by 24.5\% on ViT-Base and 28.4\% on Qwen2.5-7B~\cite{qwen25}.
Fig.~\ref{fig:quantization-analysis}(c) shows minimum error at $S=2$ for M2N2 and M3N2, and at $S=1$ for M2N4.
Beyond these optima, larger $S$ extends the range but widens gaps, increasing error.
Both 5-bit ASIQ formats retain lower error than INT5 as more weights share one array scale (Fig.~\ref{fig:quantization-analysis}(d)).
At $4096\times4096$, Qwen2.5-7B errors are 56.10\% for INT5, 25.47\% for M3S2N2, and 22.27\% for M2S1N4.
M3S2N2 instead outperforms M2S1N4 at $128\times128$, so the preferred format depends on scale granularity.

\suppressfloats[t]
\begin{figure}[t]
    \centering
    \includegraphics[width=\columnwidth]{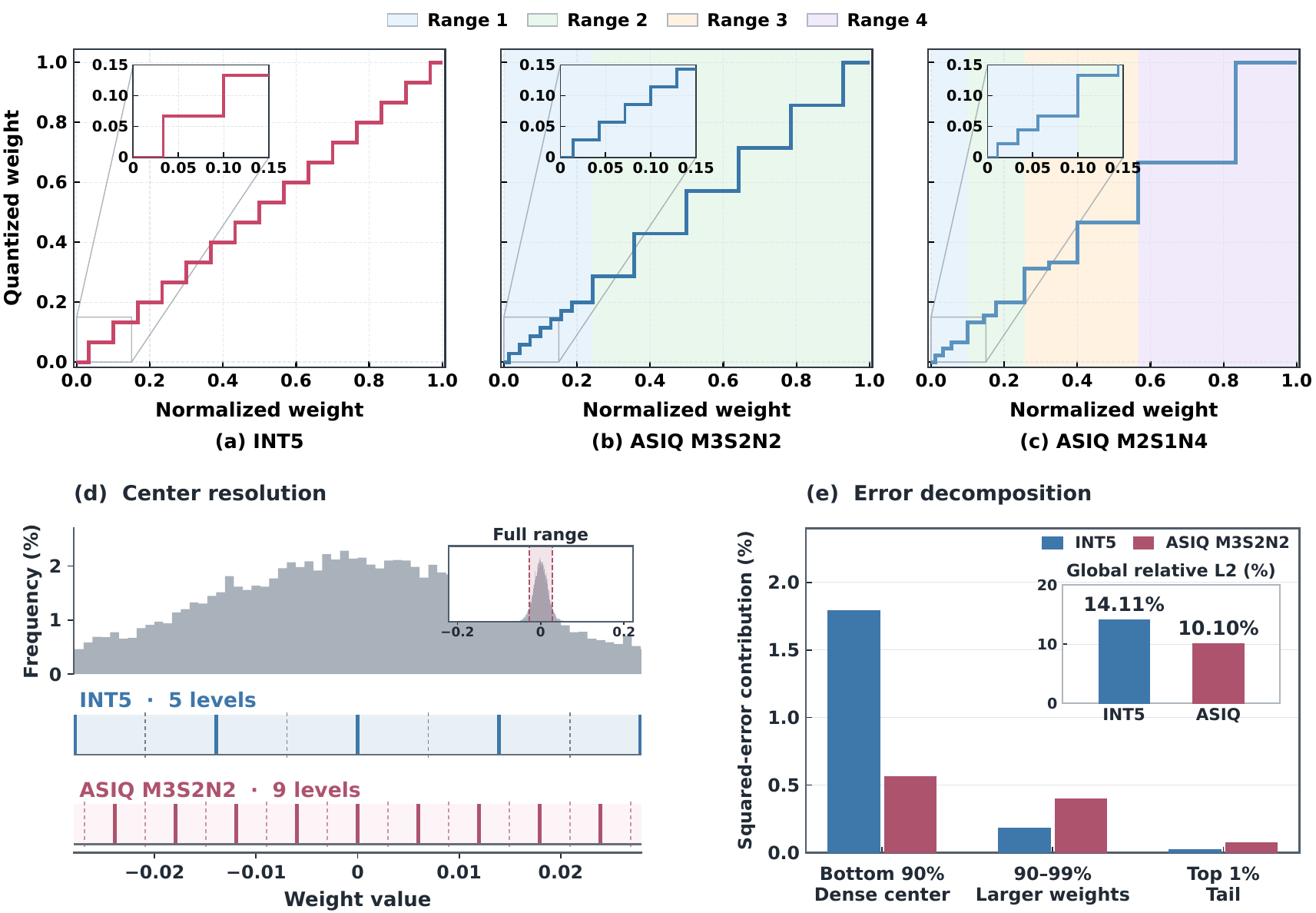}
    \caption{Quantization mechanism: (a)--(c) quantization maps, (d) resolution near zero, and (e) error decomposition.}
    \label{fig:quantization-mechanism}
\end{figure}

Fig.~\ref{fig:quantization-mechanism}(a)--(c) show how ASIQ redistributes resolution at the same 5-bit capacity: finer steps resolve small weights near zero, while coarser steps cover larger magnitudes.
In the Qwen2.5-7B array in Fig.~\ref{fig:quantization-mechanism}(d), M3S2N2 provides nine levels in the central window versus five for INT5, narrowing the interval mapped to zero.
For the full model, Fig.~\ref{fig:quantization-mechanism}(e) groups weights by magnitude rank within each array.
Relative to INT5, M3S2N2 reduces squared error by 68.8\% for the bottom 90\% of weights but increases it for higher-magnitude groups.
The reduction for small weights outweighs the penalty on larger weights, lowering global relative $L_2$ error from 14.11\% to 10.10\%.

\begin{figure*}[!t]
    \centering
    \includegraphics[width=\textwidth]{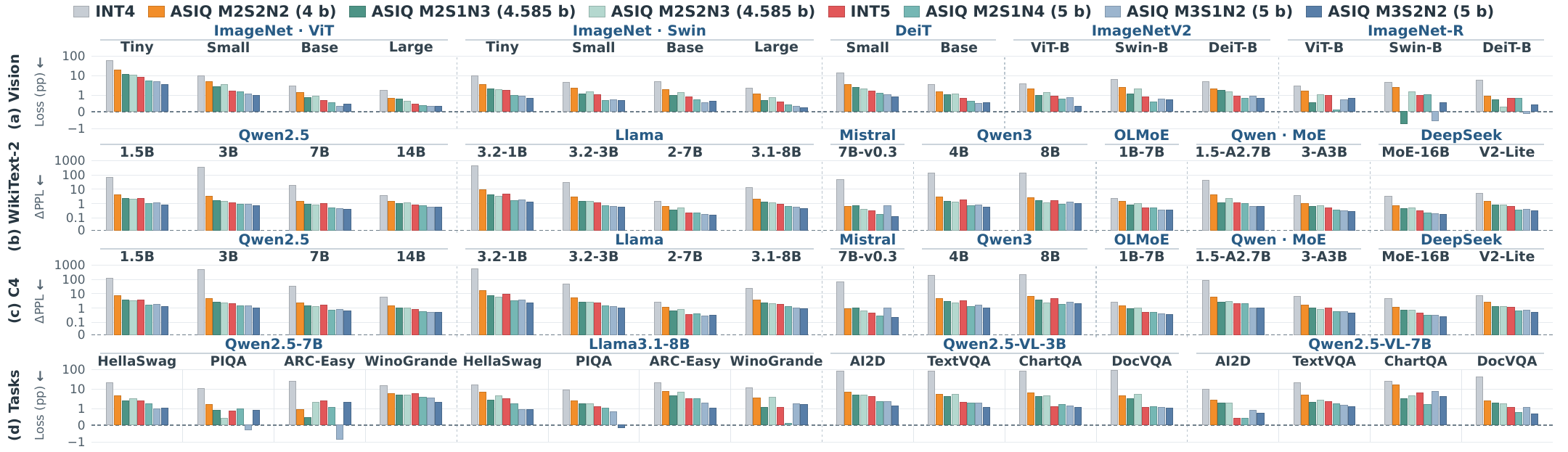}
    \caption{Task performance relative to BF16 on (a) vision tasks, (b) WikiText-2, (c) C4, and (d) downstream tasks.}
    \label{fig:accuracy}
\end{figure*}

\textbf{End-to-end task performance.}
Fig.~\ref{fig:accuracy} compares eight fixed quantization formats across 64 model--task combinations.
The symmetric-log axes show accuracy or task-score loss (percentage points) and perplexity (PPL) increase relative to bfloat16 (BF16).
At matched bit capacities, M2S2N2 outperforms INT4 in all 64 combinations, and M3S2N2 outperforms INT5 in 61 of 64.
For ViT-Base, M2S2N2 raises ImageNet Top-1 accuracy from 76.11\% to 77.75\%.
On Qwen3-8B~\cite{qwen3}, the same 4-bit format reduces C4 perplexity from 224.82 to 17.91.
At 5 bits, DocVQA score loss on Qwen2.5-VL-7B~\cite{qwen25vl} falls from 1.17 percentage points with INT5 to 0.52 with M3S2N2.
These gains span vision models, dense and mixture-of-experts (MoE) language models, and vision--language models.

\begin{table}[!t]
    \begingroup
    \centering
    \caption{Effect of clipping on weight error and task performance.}
    \label{tab:clipping}
    \footnotesize
    \setlength{\tabcolsep}{3pt}
    \renewcommand{\arraystretch}{1.05}
    \begin{tabular*}{\columnwidth}{@{\extracolsep{\fill}}ccccccc@{}}
        \toprule
        \multirow{2}{*}{Bits} & \multirow{2}{*}{Calibration} & \multirow{2}{*}{ASIQ} & \multicolumn{2}{c}{Relative $L_2$ (\%) $\downarrow$} & \multicolumn{2}{c}{Task metric} \\
        \cmidrule(lr){4-5}\cmidrule(l){6-7}
         & & & INT & ASIQ & INT & ASIQ \\
        \midrule
        \multicolumn{7}{@{}l}{\textit{ViT-Base: ImageNet Top-1 (\%) $\uparrow$}} \\
        4 & Max-abs & M2S2N2 & 27.34 & \textbf{19.20} & 76.11 & \textbf{77.75} \\
        4 & MSE clip & M2S2N2 & \textbf{13.84} & 17.26 & 77.30 & \textbf{77.67} \\
        5 & Max-abs & M3S2N2 & 13.39 & \textbf{10.11} & 78.60 & \textbf{78.79} \\
        5 & MSE clip & M3S1N2 & \textbf{8.29} & 8.48 & 78.19 & \textbf{78.69} \\
        \midrule
        \multicolumn{7}{@{}l}{\textit{Qwen2.5-7B: WikiText-2 PPL $\downarrow$}} \\
        4 & Max-abs & M2S2N2 & 29.29 & \textbf{19.00} & 23.88 & \textbf{7.59} \\
        4 & MSE clip & M2S2N2 & \textbf{13.59} & 17.32 & 43,085.28 & \textbf{5,683.14} \\
        5 & Max-abs & M3S2N2 & 14.11 & \textbf{10.10} & 7.16 & \textbf{6.58} \\
        5 & MSE clip & M3S1N2 & \textbf{8.21} & 8.50 & 15,754.23 & \textbf{15.00} \\
        \bottomrule
    \end{tabular*}
    \par
    \endgroup
\end{table}

\begingroup
\textbf{Clipping calibration and task performance.}
We compare max-abs calibration (Figs.~\ref{fig:quantization-analysis}--\ref{fig:accuracy}) with per-array clipping optimized for weight mean squared error (MSE).
INT and ASIQ use the same 11-percentile grid (95--100\%), and ASIQ configurations are selected by aggregate weight error.
Despite clipped INT's lower $L_2$ error, max-abs ASIQ outperforms both INT calibrations in all four settings (Table~\ref{tab:clipping}).
On Qwen2.5-7B, clipping can lower weight error yet degrade task performance.
As a diagnostic, restoring clipped weights to their original values reduces INT5 perplexity from 15,754 to 6.42.
Weight MSE ignores activations and downstream error propagation~\cite{brecq}.
\par
\endgroup

\begin{figure}[!t]
    \centering
    \includegraphics[width=\columnwidth]{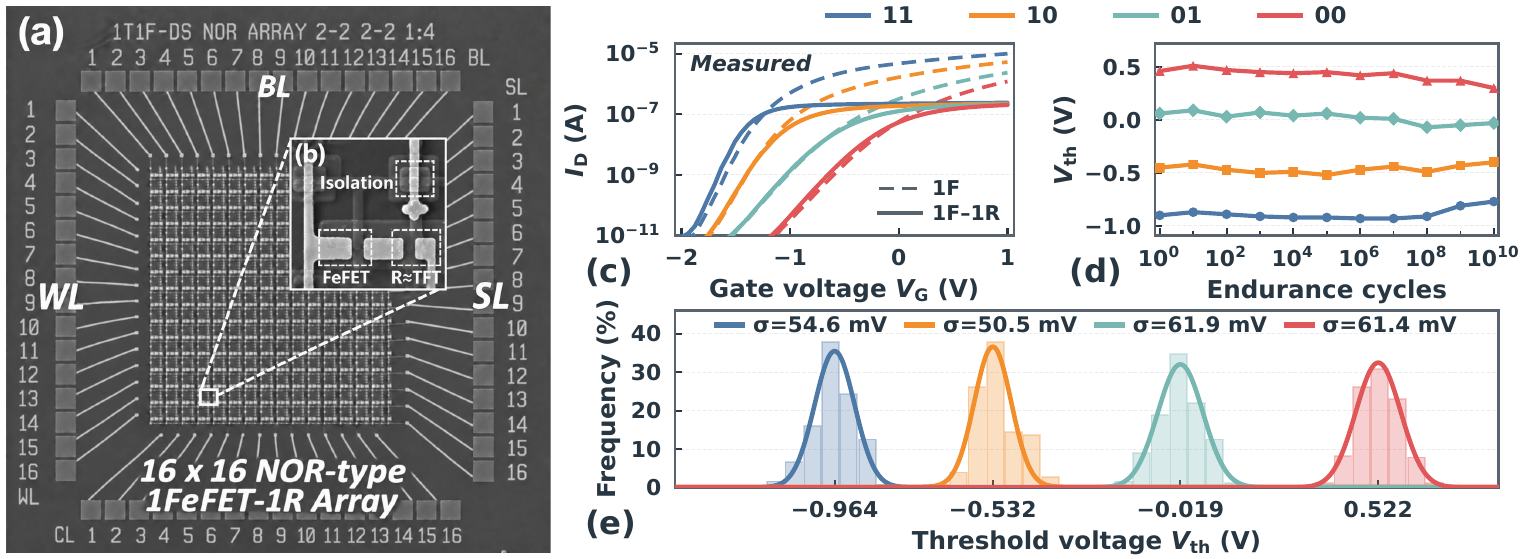}
    \caption{Fabricated 1FeFET--1R array with transistor-based current-limiting resistors and its measured characteristics: (a) and (b) micrographs, (c) transfer curves, (d) endurance, and (e) threshold histograms with fits.}
    \label{fig:device-measurement}
\end{figure}

\begin{figure}[!t]
    \centering
    \includegraphics[width=\columnwidth]{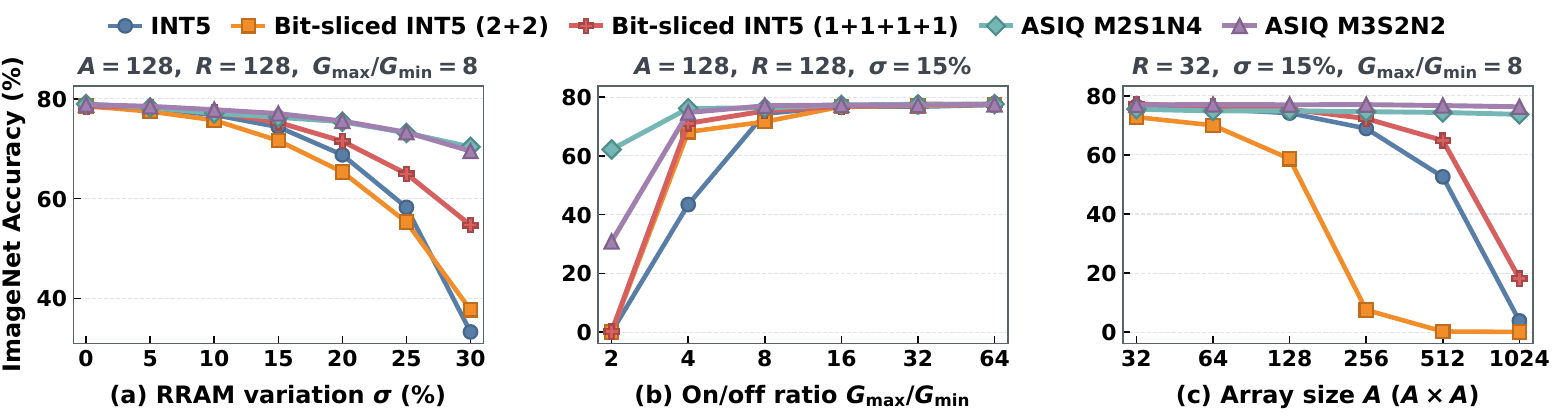}
    \caption{ViT-Base robustness versus (a) RRAM conductance variation, (b) on/off ratio, and (c) array size.}
    \label{fig:nonideal-robustness}
\end{figure}

\textbf{Device characterization and robustness.}
We fabricated and characterized a $16\times16$ 1FeFET--1R array with a thin-film transistor (TFT) as the resistive element (Fig.~\ref{fig:device-measurement}(a) and (b)).
The measured transfer curves in Fig.~\ref{fig:device-measurement}(c) show that programming the FeFET shifts the turn-on voltage, while the series resistive element limits the ON-state current.
The four threshold states remain separated through $10^{10}$ switching cycles (Fig.~\ref{fig:device-measurement}(d)).
In Fig.~\ref{fig:device-measurement}(e), the fitted threshold distributions have adjacent mean separations of 0.43--0.54\,V and standard deviations of 50.5--61.9\,mV, supporting distinct read-voltage windows for scale selection.

Fig.~\ref{fig:nonideal-robustness} compares simulated ViT-Base Top-1 accuracy on ImageNet under RRAM nonidealities.
For conductance variation with a relative standard deviation of $\sigma=30\%$ and an on/off ratio of eight, M3S2N2 retains 69.54\% accuracy, compared with 33.32\% for INT5 and 54.70\% for 1-bit-sliced INT5 (Fig.~\ref{fig:nonideal-robustness}(a)).
At an on/off ratio of four and $\sigma=15\%$, M2S1N4 achieves 76.18\% accuracy versus 43.44\% for INT5 (Fig.~\ref{fig:nonideal-robustness}(b)).
Within a fixed conductance window, low-bit mantissas widen RRAM level spacing and reduce the ratio $G_{\min}/\Delta G$.
This reduces sensitivity to conductance errors while the FeFET preserves scale information.
The array-size sweep in Fig.~\ref{fig:nonideal-robustness}(c) fixes the active row count at $R=32$.
At $\sigma=15\%$ and an on/off ratio of eight, M3S2N2 retains 76.28\% accuracy on a $1024\times1024$ array despite the coarser scale granularity.

\suppressfloats[t]
\begin{figure}[t]
    \centering
    \includegraphics[width=\columnwidth]{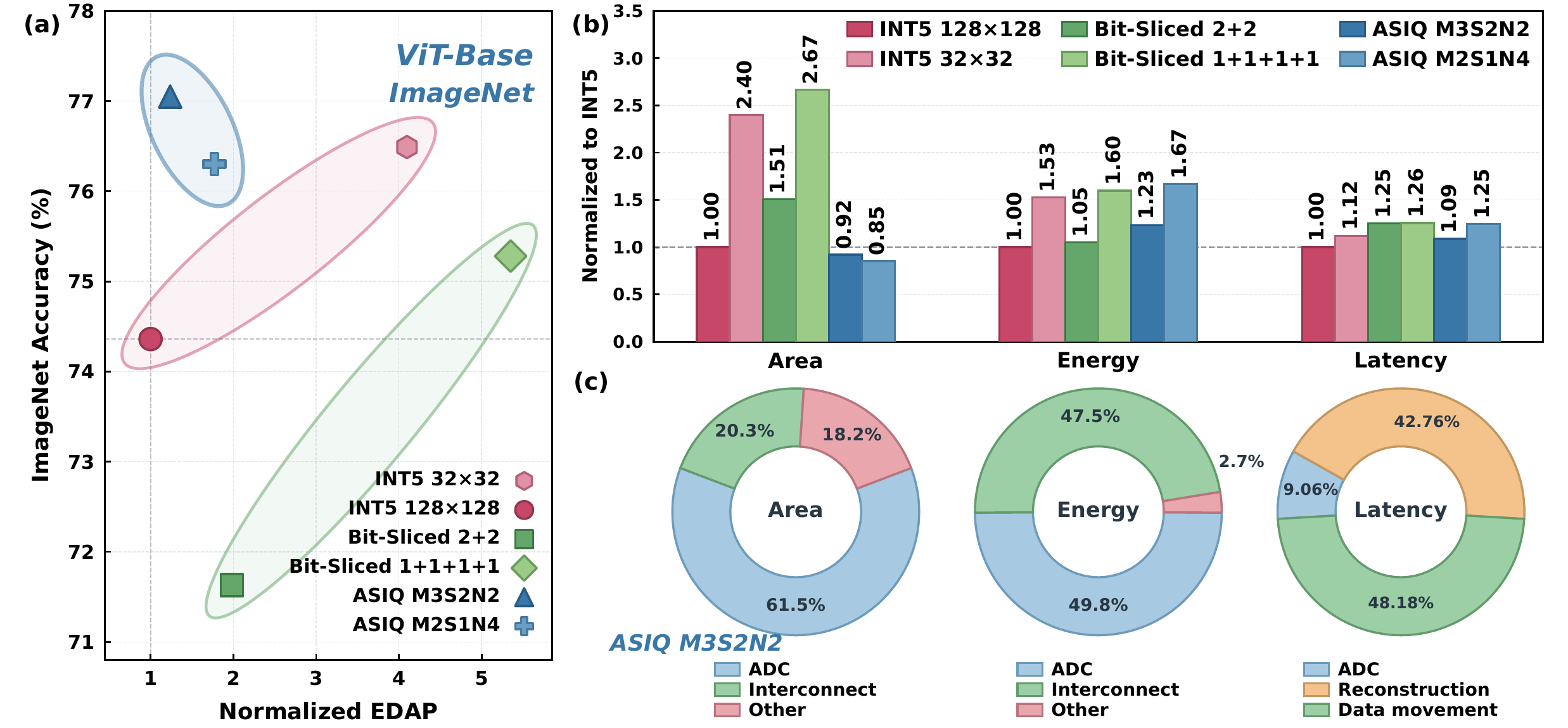}
    \caption{Hardware evaluation: (a) accuracy versus normalized EDAP, (b) normalized area, energy, and latency, and (c) M3S2N2 cost breakdown.}
    \label{fig:ppa}
\end{figure}

\textbf{Accuracy--hardware trade-offs.}
Hardware costs are evaluated on ViT-Base linear layers, with latencies summed for sequential execution.
Unless otherwise stated, all rows of each $128\times128$ array are active, 1-bit DACs apply bit-serial INT8 inputs, and four columns share each ADC.
ADCs cover the nominal integer partial-sum range with an effective number of bits (ENOB) of 11, 9, 8, 10, and 9 for INT5, 2-bit-sliced INT5, 1-bit-sliced INT5, M3S2N2, and M2S1N4, respectively.
We also evaluate INT5 on $32\times32$ arrays with a 9-bit ADC ENOB and adapted tile layout under the same cost model.
The estimates include buffering and on-chip data movement.

Fig.~\ref{fig:ppa}(a) compares full-model ImageNet accuracy at $\sigma=15\%$ and an on/off ratio of eight with the aggregate energy--delay--area product (EDAP).
All hardware metrics are normalized to INT5 on $128\times128$ arrays.
At this array size, M3S2N2 achieves 77.05\% accuracy versus 74.36\% for INT5, with an EDAP of 1.24.
Using $32\times32$ arrays for INT5 improves accuracy to 76.49\% but raises EDAP to 4.10.
M3S2N2 thus achieves 0.56 percentage points higher accuracy with 69.8\% lower EDAP while retaining $128\times128$ arrays.
Its area, energy, and latency are also lower than those of INT5 on $32\times32$ arrays, as shown in Fig.~\ref{fig:ppa}(b).

Low-bit mantissas reduce converter area, while array and ADC reuse limits area overhead.
Repeated conversions and local reconstruction increase dynamic energy and latency.
In Fig.~\ref{fig:ppa}(c), ADCs account for 61.5\% of M3S2N2 area and 49.8\% of energy, while interconnect accounts for 47.5\% of energy.
Along the execution paths that determine latency, reconstruction and data movement dominate at 42.76\% and 48.18\%, respectively, while readout accounts for 9.06\%.
Resident inputs and local partial sums avoid reloading inputs and transferring intermediate results, while output processing masks much of the additional readout time.
The two- and four-step formats therefore incur latency overheads of 8.8\% and 24.6\% over INT5 on $128\times128$ arrays, respectively.

\section{Conclusion}
ASIQ combines per-weight discrete scales with low-bit integer mantissas to improve weight representation at a fixed bit budget.
The FeFET--RRAM CIM architecture jointly encodes both components for threshold-selective cumulative readout and local shift accumulation in a shared array.
Evaluations across 28 models demonstrate improved task performance, while device measurements support scale selection and simulations show greater tolerance to RRAM nonidealities.
ASIQ also achieves lower EDAP than INT at comparable accuracy.

\clearpage

\renewcommand{\IEEEbibitemsep}{0.175pt plus 0.5pt}
\IEEEtriggercmd{\newpage\setlength{\itemsep}{0pt plus 0.5pt}}
\IEEEtriggeratref{20}
\bibliographystyle{IEEEtran}
\bibliography{refs}

\end{document}